\documentclass{optica-article}

\journal{opticajournal} 

\articletype{Research Article}

\usepackage{lineno}

\usepackage{siunitx}

\newcommand{\ns}[1]{\SI{#1}{\nano\second}}
\newcommand{\us}[1]{\SI{#1}{\micro\second}}
\newcommand{\ps}[1]{\SI{#1}{\pico\second}}
\newcommand{\nm}[1]{\SI{#1}{\nano\meter}}
\newcommand{\GHz}[1]{\SI{#1}{\giga\hertz}}
\newcommand{\MHz}[1]{\SI{#1}{\mega\hertz}}
\newcommand{\uW}[1]{\SI{#1}{\micro\watt}}
\newcommand{\V}[1]{\SI{#1}{\volt}}
\newcommand{\mV}[1]{\SI{#1}{\milli\volt}}
\newcommand{\mA}[1]{\SI{#1}{\milli\ampere}}

\begin{document}

\title{Neuromorphic Optical Cochlea with Photonic-Electronic Spiking Neurons for High-Speed Signal Frequency Analysis}

\author{Dafydd Owen-Newns,\authormark{1,*} Andrew Adair,\authormark{1} Jos\'{e} Figueiredo, \authormark{2} Qusay Al-Taai, \authormark{3} Edward Wasige, \authormark{3} Bruno Romeira, \authormark{4} and Antonio Hurtado\authormark{1}}

\address{\authormark{1}Institute of Photonics, SUPA Department of Physics, University of Strathclyde, Glasgow, UK.\\
\authormark{2}Departamento de Física da Faculdade de Ciências da Universidade de Lisboa, Lisbon, Portugal\\
\authormark{3}Division of Electronics and Nanoscale Engineering, School of Engineering, University of Glasgow, Glasgow, United Kingdom\\
\authormark{4}INL - International Iberian Nanotechnology Laboratory, Braga 4715-330, Portugal}

\email{\authormark{*}dafydd.owen-newns@strath.ac.uk} 


\begin{abstract*} 
Neuromorphic computing, inspired by the efficiency of biological neurons, offers promising directions for artificial intelligence. Photonic approaches are especially attractive for their high bandwidth, low crosstalk, and parallelism. Resonant tunnelling diodes (RTDs) are emerging building blocks for such hardware, as they exhibit key neuron-like dynamics, including excitable spiking and refractoriness, while promising high speed, energy efficiency, and compact size. Here, we demonstrate RTDs as resonate-and-fire neurons with a resonant frequency tuneable through circuit impedance. We then present a 25-channel photonic-electronic RTD “cochlea”, mimicking the frequency selectivity of the basilar membrane, which encodes optical signals, including resampled spoken-digit audio from the Heidelberg dataset, into spatially multiplexed, GHz-rate spike trains. RTD arrays thus offer a compact, fast, and efficient platform for photonic neuromorphic time-frequency analysis.

\end{abstract*}

\section{Introduction}
In signal processing, the spectrogram provides a fundamental representation of how the spectral content of a signal evolves over time, measuring the distribution of power across single-frequency sinusoidal components within short temporal windows. This time–frequency representation underpins a wide range of applications, from audio analysis and speech recognition to radar and wireless communications \cite{OppenheimAlanV.1989Dsp}. Conventionally, spectrograms are computed using digital signal processing (DSP) techniques, through evaluating the magnitude of the Short-Time Fourier Transform (STFT), which is efficiently implemented via the Fast Fourier Transform (FFT). While highly versatile, digital approaches require digitisation through analogue-to-digital conversion (ADC), followed by numerical computation on digital processors. This introduces latency, consumes significant energy, and imposes bandwidth limitations, particularly in scenarios involving high-frequency or high-throughput data streams.

An alternative system, rooted in analogue signal processing, is the use of filter-bank architectures\cite{VetterliMartin1986Fbap,VetterliM.1992Wafb,ZhangLei2009Mprf,LyonR.F.1988Aaec}. In this approach, the input signal is passed through a parallel array of distinct (linear) band-pass filters,  and the output power of each channel is monitored to reconstruct the signal’s spectral composition. This method performs an operation analogous to the STFT in continuous time, effectively providing an instantaneous mapping of frequency content without the need for sampling or digital computation. In contrast with established digital signal processing methods, analogue implementations offer advantages in terms of speed, energy efficiency, and hardware simplicity, making them particularly attractive for real-time and edge-processing applications. 

In this work, we extend the concept of analogue spectrogram generation by replacing conventional linear filters with nonlinear, frequency-selective photonic-electronic neuromorphic spiking elements based on resonate-and-fire (RaF) neuron models. Specifically, we introduce a spiking spectrogram framework in which each “filter” is realised by a fast, efficient and light-sensitive resonate-and-fire neuron that responds selectively to a narrow band of input frequencies and encodes signal strength through the presence of spikes. This preserves the parallel, real-time advantages of analogue filter banks, and also introduces a high-speed neuromorphic encoding scheme in which spectral information is represented in the temporal patterns of spike trains rather than continuous amplitudes. Such representations benefit from the dual analogue-digital nature of neuron-like spike representation, and are inherently compatible with event-based processing and may enable more efficient computation in neuromorphic systems.

Resonate-and-fire neurons are a model of spiking neuron that respond strongly to oscillating signals \cite{IzhikevichEugeneM.2001Rn, Auge2020RafNA}, rather than the overall amplitude of their input as integrate-and-fire neurons do. Their sub-threshold dynamics follow those of a damped harmonic oscillator, such that inputs whose frequency matches the resonant frequency of the neuron, or whose pulses are timed to reinforce successive oscillation cycles, build up the internal state strongly, while off-resonance inputs of comparable amplitude tend to cancel and produce little response. This ability to respond to spectral information has found RaF neurons used for radio-frequency based tasks, such as detecting interference in radar signals\cite{HilleJulian2022RNfR} and as pre-processing units to a spiking neural network classifying radio signals\cite{WuDengyu2026NWSC}. Following the many theoretical developments, RaF neurons have seen implementation in electronic hardware, using digital circuits\cite{LeTrung-Khanh2023MaDo}, and integrated CMOS technology\cite{LeoGiuseppe2025AAMR,YongXuCheng2026ALRN}.

To implement the photonic-electronic resonate-and-fire neurons at the core of this work, we use devices named Resonant Tunnelling Diodes (RTDs). RTDs are semiconductor devices incorporating a double-barrier quantum well structure, typically on the order of \nm{10} in width, that permits electron tunnelling. Owing to this double-barrier configuration, electrons incident at specific energies can achieve a tunnelling probability approaching 100\%, a process known as resonant tunnelling. This effect produces the distinctive nonlinear, N-shaped current–voltage (I–V) characteristic of RTDs, featuring a localized current peak at resonance followed by a region of negative differential resistance (NDR) as the system moves off-resonance\cite{Ironside2023Rtdp,Schulman1996Pbrc}. The ultrafast nature of electron tunnelling, combined with this pronounced nonlinearity, has enabled RTDs to function as high-frequency oscillators operating in the terahertz range for telecommunications applications. 

More recently, these properties have been exploited in neuromorphic systems, where RTDs can serve as spiking neurons. Such devices are capable of exhibiting neuron-like behaviours, including excitable spiking, spike bursting, and integrate-and-fire dynamics\cite{PhysRevApplied.15.034017,PhysRevApplied.17.024072}. Prior studies have demonstrated RTD-based photonic neuromorphic implementations by directly coupling RTDs with optical components such as photodetectors for signal reception and laser diodes for optical transmission\cite{HejdaMatej2024POSL,OwenNewnsDafydd2026NPPa}. Additionally, RTDs have been fabricated with integrated photodetecting layers, enabling incident light to be directly converted into input current within the device itself\cite{Qusay2023}.

\begin{figure}[htbp]
    \centering
    \includegraphics[width=0.8\linewidth]{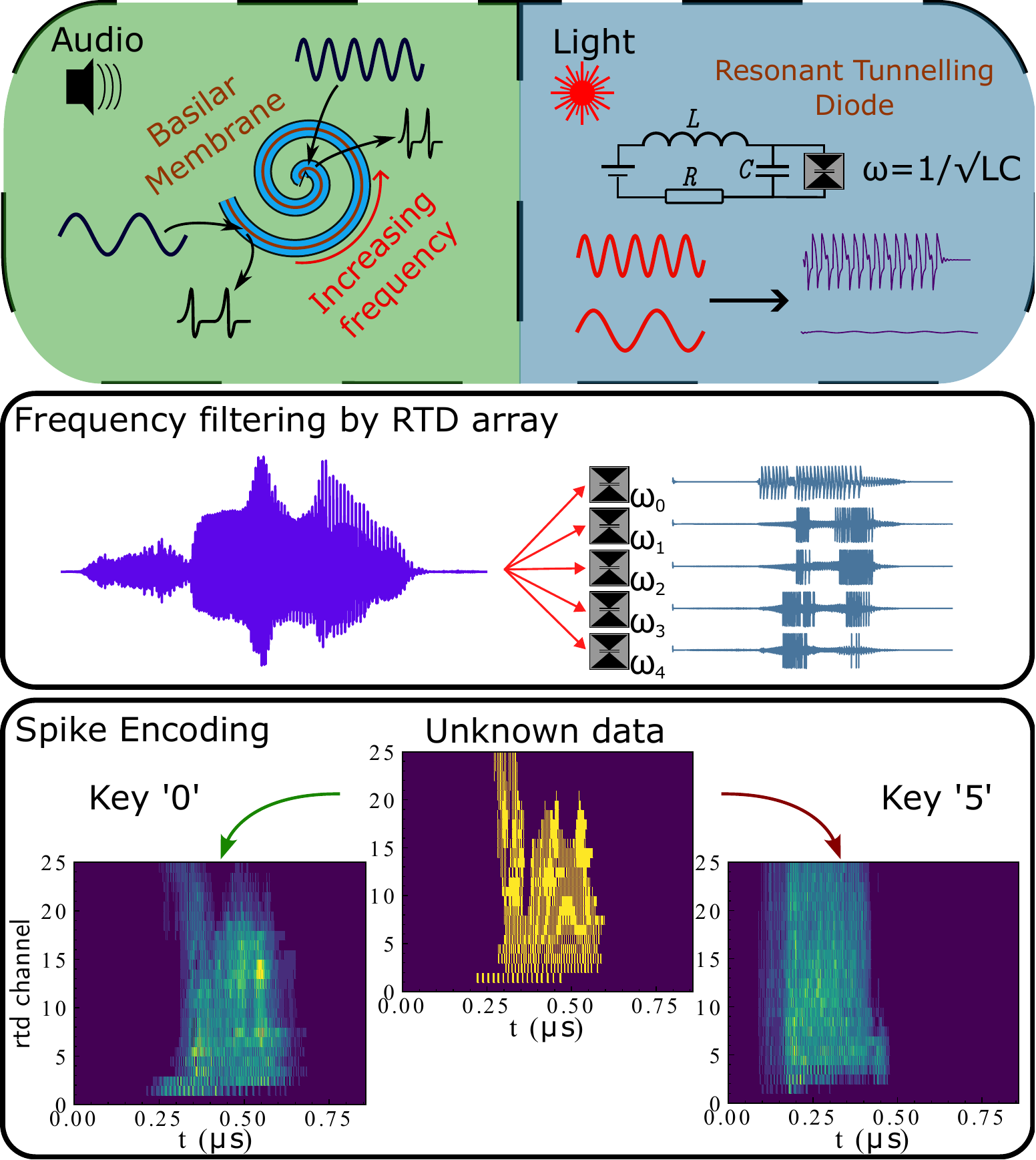}
    \caption{Concept of the photonic-electronic cochlea built from resonate-and-fire (RaF) RTD neurons. (Top) Analogy between the biological cochlea, where the basilar membrane spatially separates the frequency components of sound along its length, and the proposed photonic system, where an RTD circuit with tunable inductance and capacitance acts as a frequency-selective resonate-and-fire neuron: an optical input at (or near to) the neuron’s resonant frequency $\omega=1/\sqrt{LC}$ causes the neuron to fire spikes, while other frequencies do not. (Middle) A parallel array of RTD neurons, each tuned to a different resonant frequency, filters an input waveform (left) into a set of spatially multiplexed spike trains (right). (Bottom) Example application to spoken-digit classification: composite spike-train “keys” built from known examples of the digits ‘0’ and ‘5’ are compared against the spike response to an unknown input to identify the spoken digit.}
    \label{fig:opening}
\end{figure}

Recent work has demonstrated a photonic-electronic spiking RTD neuron operating as a resonate-and-fire element that was able to emit spikes when modulated with a signal with an optical input signal with a frequency in a fixed, narrow band (and sufficient amplitude) \cite{AdairAndrew2026Rpsn}. In that work, the resonate-and-fire behaviour was used to process input trains of optical pulses - only emitting a spike when the input pulses were separated by a set time, as determined by the resonant frequency of the neuron. 

Building on this first report, in this new work we now provide a first demonstration that by changing the parameters of the circuit - e.g. the inductance, capacitance and resistance - around the RTD neuron, the central resonant frequency of the neuron can be changed and effectively tuned. As shown in Figure \ref{fig:opening}, this critical feature allows the use of an array of RTDs as a photonic 'cochlea' system: Inside the cochlea of the inner ear, the basilar membrane spatially separates the frequency components of incoming sound stimuli resulting from varying stiffness (and so resonant frequency) along its length, and so the time-frequency information of incoming sound inputs is encoded into spatially multiplexed spike trains, while here we show how the array of RTDs, each with a different resonant frequency, can produce similar spatially multiplexed spike trains, representing the frequency components of high-speed input optical signals. We further demonstrate that this scheme produces useful encodings of data by inputting analogue signals, namely audio samples from the 'Heidelberg spoken digit' dataset \cite{CramerBenjamin2022THSD} (resampled at high speed) to the photonic-electronic RTD cochlea. We also show the decoding of the resulting high-speed electronic spike trains by a simple method of comparison, recovering with high fidelity the encoded inputs.

\section{Experimental Methods}
\label{sec:exp}

\begin{figure}[htbp]
    \centering
    \includegraphics[width=0.8\linewidth]{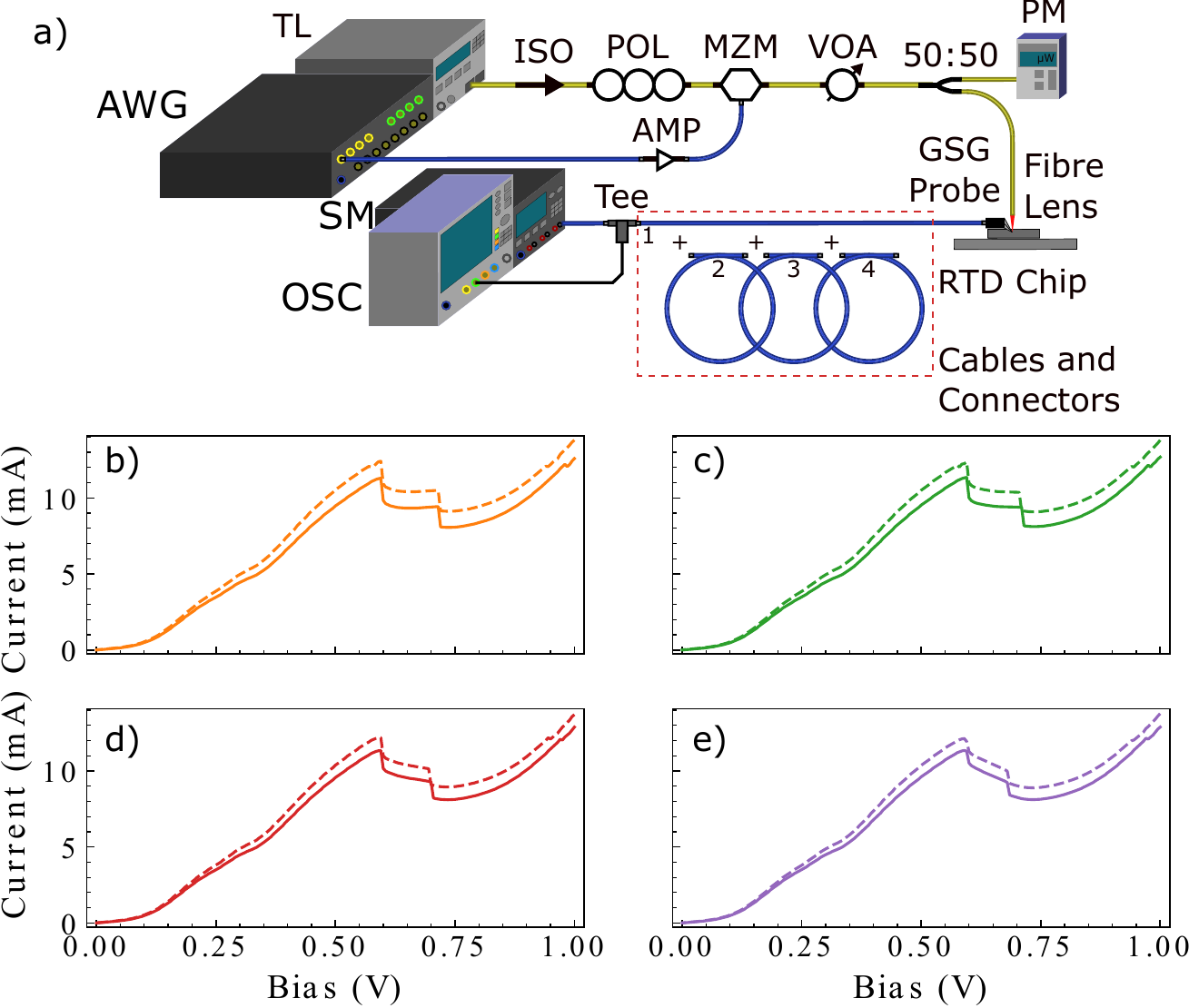}
    \caption{(a) Experimental setup for optical injection into the light-sensitive RTD resonate-and-fire neuron. For these experiments, the same RTD device is used in all cases. A tuneable laser (TL) provides light that is amplitude modulated by a Mach-Zehnder modulator (MZM) and directed onto the RTD by a lens-ended fibre. Components such as the polarisation controller (POL) and attenuator (VOA) allow for best coupling efficiency and control of the power landing on the RTD. The bias voltage across the RTD is set by a sourcemeter (SM), while a real-time oscilloscope (OSC) records the instantaneous voltage across the RTD. The connection from the sourcemeter to the RTD is extended by addition of additional 1\,m SMA cables, which adds increasing parasitic impedance. (b–e) Measured current–voltage (IV) characteristics of the RTD circuit with different numbers of added SMA cables: (b) 4 cables, (c) 3 cables, (d) 2 cables, (e) 1 cables, under dark conditions (solid lines) and \uW{500} CW illumination at \nm{1550} (dashed lines).}
    \label{fig:setup}
\end{figure}

Figure \ref{fig:setup} (a) shows the experimental setup used to investigate the light-sensitive spiking RTD neuron used in this work and demonstrate its tuneable resonate-and-fire frequency. The measured IV curves of the RTD in each configuration of the circuit are shown in Figs. \ref{fig:setup} (b-e). The setup consisted of a bias controller (Keysight E36312) that was used to apply the DC voltage bias to the RTD. This was connected to a bias-tee that in turn connected to a real-time oscilloscope (Rohde and Schwartz RTP, \GHz{16}) on one branch, and a GSG probe used to drive the RTD on the other. In order to introduce capacitance and inductance into the system in sufficiently small amounts (comparable to the existing reactance of the circuit), additional \SI{1}{\meter} lengths of SMA cables were connected in between the bias-tee and the GSG probe. For the experiments in this work, between 1 and 4 additional \SI{1}{\meter} lengths of SMA cables were added to this point to modify the circuit reactance and thus its frequency response as a result.

A 12\,GSa/s arbitrary wave generator (AWG, Keysight M8190A 12\,GSa/s) supplied the RF signals used to control a \GHz{10} Mach-Zehnder Modulator (MZM) that modulated the amplitude of light signals generated by a \nm{1550} tunable laser source (Santec WSL110). The modulated optical signal was subsequently injected into the photo-sensitive window of the RTD via a lens-ended optical fibre. The average optical power injected onto the photo-detecting RTD was set to \uW{500}, and the position of the lens-ended fibre was adjusted to achieve maximum coupling efficiency. A coupling loss of \SI{3}{\decibel} was estimated for this system \cite{Zhang2024}.

The IV curves in Fig. \ref{fig:setup} (b-e, representing the configurations of the circuit with \SI{4}{\meter} of SMA cable to \SI{1}{\meter} of SMA cable respectively) show the mean current in the RTD circuits at bias voltages between \V{0} and \V{1}, under no illumination, and when subject to illumination of \uW{500} of \nm{1550} CW light. The region of negative differential resistance (NDR) can be seen as a 'step down' in current between the so-called 'peak' and 'valley' points of the IV curve (representing the state in which the RTD is constantly spiking), beginning at approx. \V{0.6}. The upper voltage of the NDR region occurs over a small range ($\approx$\mV{30} from \V{0.68} to \V{0.71}), due to the small additional resistance from the extra cables. Under illumination of \uW{500} at a bias of \V{0.75}, the current in the circuit increased by $\sim$\mA{1}, for all circuit configurations.

Since the reactance of the circuit controls the speed at which the voltage and current change, this determines the resonant frequency and duration of spikes fired by the RTD neuron. For our experimental setup, the resonant frequencies observed were in the MHz range, and each spike lasted $\sim$\ns{200}. With reduced reactance across the circuit, it may be possible to create RTD neurons with spikes lasting less than \ns{1}, and with resonant frequencies in the GHz range, as reported in previous studies \cite{PhysRevApplied.17.024072}. 

\section{Results}

In this section, we investigate the oscillatory response shown by the RTD neuron circuit when biased in the valley region of its IV curve, and demonstrate how the resonant frequency of these oscillations can be controlled by adjusting the impedance of the circuit. In experiment, this is done by adding lengths of SMA cable to the circuit, introducing increased parasitic capacitance and inductance, explained further in the experimental section (section \ref{sec:exp}).

\subsection{Measurement of the Resonant Frequency of the photonic-electronic RTD neuron}

\begin{figure}[htbp]
    \centering
    \includegraphics[width=0.8\linewidth]{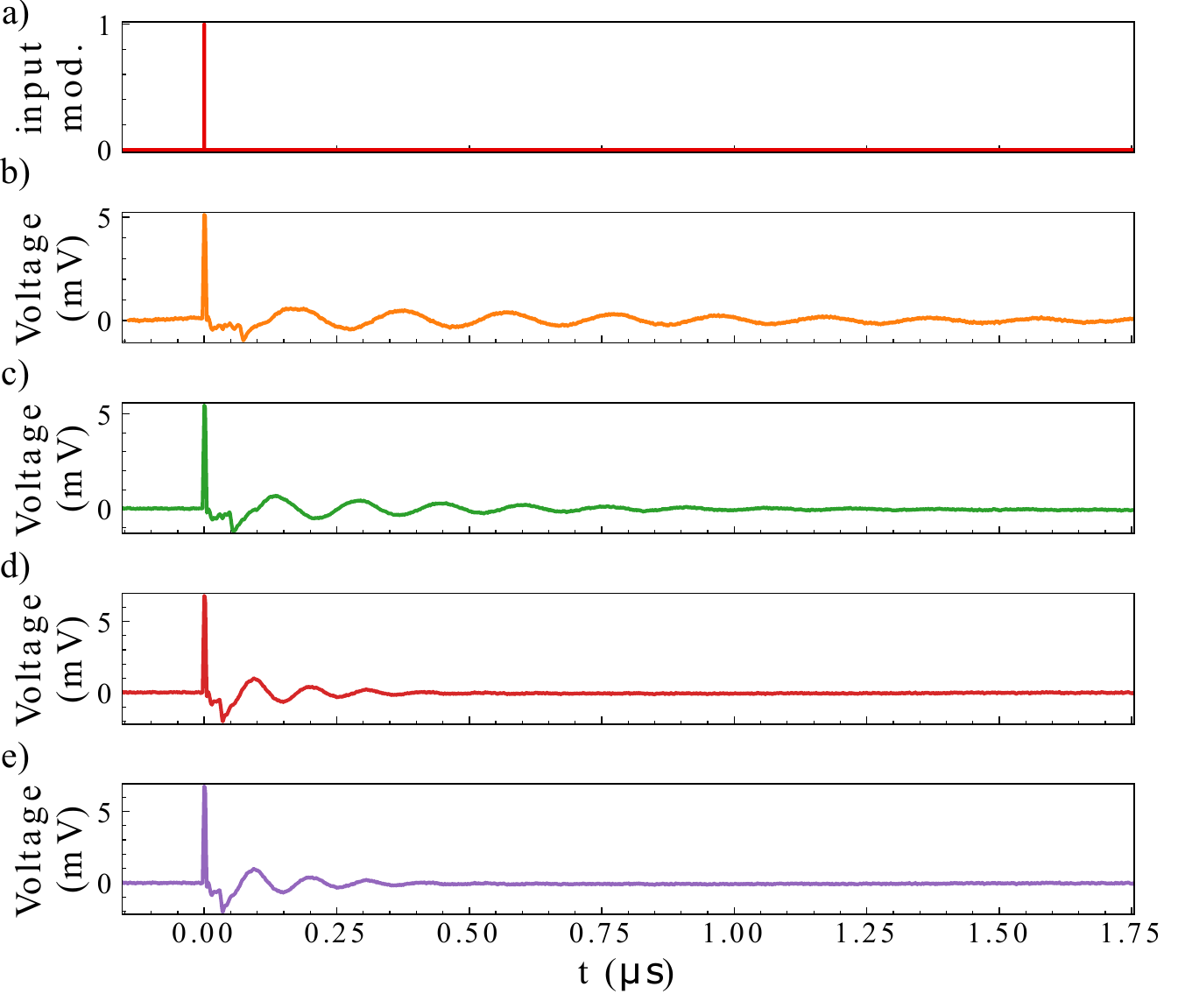}
    \caption{Impulse response of the RTD circuit, used to determine each device's natural oscillation frequency. (a) Optical trigger pulse (\ps{100} duration, \uW{500} average power at \nm{1550}) applied to the RTD, biased in the IV curve valley. (b-e) Resulting decaying voltage oscillations for the four configurations investigated. These correspond to RTD systems with different lengths of added SMA cable: 4 (b), 3 (c), 2 (d) and 1 (e). Each added length of cable increases the circuit's inductance and capacitance, lowering the oscillation frequency. A short (\ps{100}, \mV{2}) transient precedes the oscillations in every trace representing the immediate response to the optical modulation.}
    \label{fig:imp:exp}
\end{figure}

To understand and use the RTD as a light-sensitive Resonate-and-Fire neuron, the resonant frequency of the voltage oscillations in the near-linear regime must be known. This can be measured by two methods: applying a short, sub-threshold input perturbation to the RTD, and observing the period of the resulting oscillations (i.e. measuring the impulse response), or by applying a frequency swept input (a sine wave with frequency that increases over time) and finding the frequency that causes the strongest response \cite{AdairAndrew2026Rpsn}.

Figure \ref{fig:imp:exp} shows the impulse responses of the RTD circuit for different impedances, resulting from the addition of \SI{1}{\meter} up to \SI{4}{\meter} of SMA cable to the circuit (as shown in the experimental setup in Figure \ref{fig:setup}(a)), caused by an input optical pulse lasting \ps{100}, using \uW{500} of \nm{1550} light (Fig. \ref{fig:imp:exp}(a)). While the amplitude of the optical input pulse is high, the duration is not long enough to cause the RTD to enter the spiking trajectory, and so we are able to observe the oscillations in the voltage in the near-linear regime as the RTD returns to equilibrium. The frequency of these oscillations is exactly the natural frequency of the harmonic-oscillator like linear approximation of the valley-biased RTD.

In each case, the bias voltage was set such that the RTD was as near to the unstable NDR region as possible while still producing a stable output. Due to the additional resistance from each cable length added in each case, this operation point is moved by several mVs (from \V{0.696} using 1 length of SMA cable, to \V{0.718} using 4 lengths). Additionally, the oscillations were preceded by a short transient response (observed as a \ps{100}, $\sim$\mV{5} increase). From this, we can determine the resonant frequencies for each circuit configuration to be approx. \MHz{20}, \MHz{10}, \MHz{6.7}, and \MHz{5} with 1,2,3, and 4 lengths of SMA cable respectively, as shown in Fig. \ref{fig:imp:exp}. This inverse-proportionality progression suggests that each additional SMA cable contributes an equal impedance to the circuit, as we had assumed; permitting controllable tuning of the resonant response of the system.

\begin{figure}[htbp]
    \centering
    \includegraphics[width=0.8\linewidth]{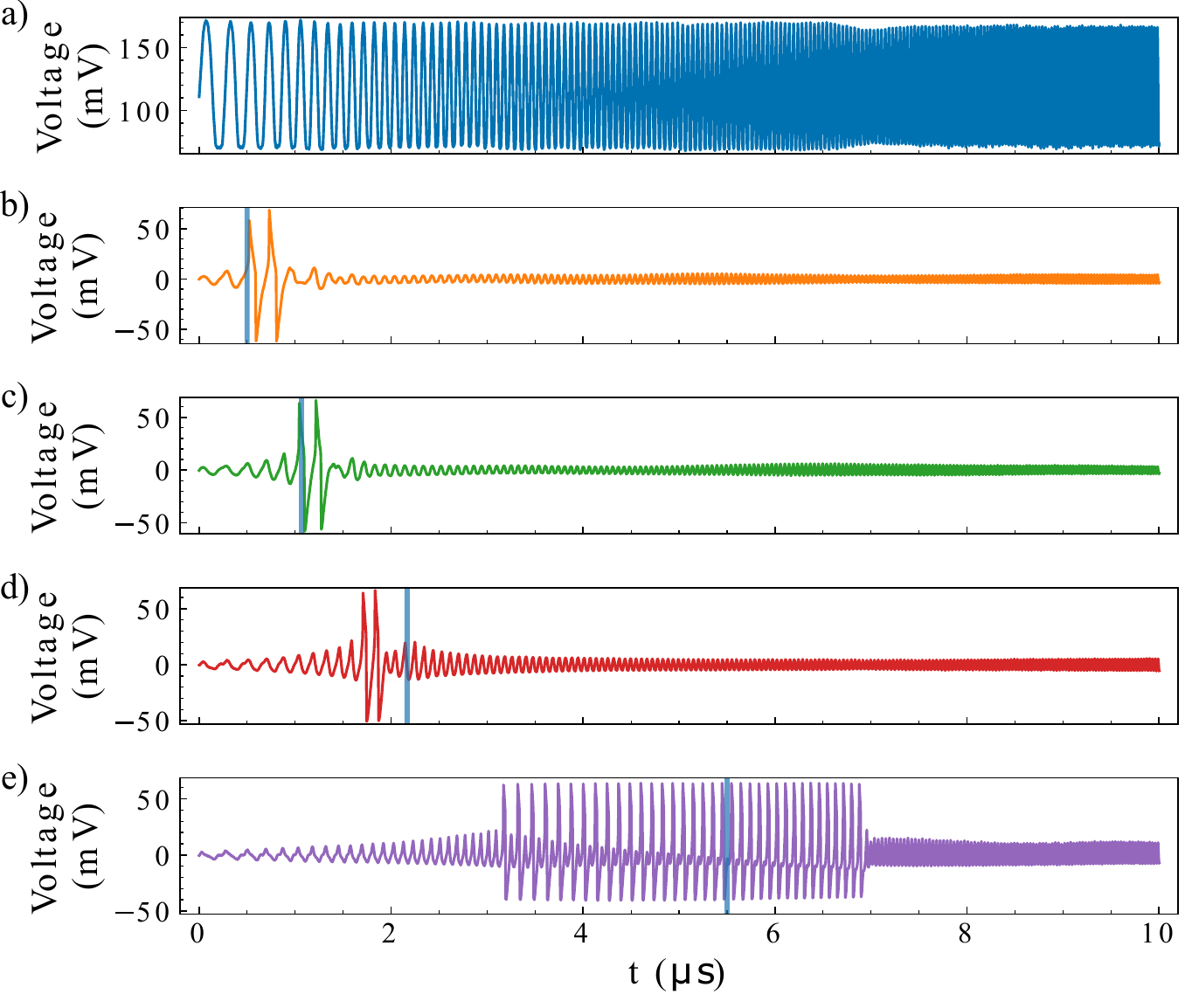}
    \caption{Frequency response of each RTD device to a chirped optical input, used to identify the frequency band over which each device spikes. (a) Reference trace of the chirped drive signal, whose frequency increases over time, at \SI{3}{\mega\hertz\per\micro\second} from \MHz{3.5} to \MHz{33.5} over \us{10}. (b-e) Voltage response of each RTD circuit configuration (\SI{4}{\meter} to \SI{1}{\meter} of cable length, b-e) as the modulation frequency is swept. Each device begins spiking when the instantaneous drive frequency approaches its resonant frequency, then returns to low-amplitude oscillation once the sweep moves past it. Vertical lines mark the resonant frequency of each device determined from the impulse response measurements of Figure \ref{fig:imp:exp}. These fall slightly ahead of the centre of each spiking burst, reflecting the increased effect of the nonlinearity in the RTD circuit at larger oscillation amplitudes.}
    \label{fig:freqs:exp}
\end{figure}

Since the spike activation threshold voltage is slightly beyond the range at which the linear approximation holds well, we also measured directly the modulation frequencies that would cause the light-sensitive RTD neuron to emit spikes. This was done in the experimental results shown in Fig. \ref{fig:freqs:exp}, applying to the system a chirped optical input modulation, that sweeps through a range of frequencies, at a speed at which the experimentally measured RTD neuron can respond. Fig. \ref{fig:freqs:exp}(a) shows the chirped optical input signal whose applied to the RTD neurons whose frequency sweep was set increasing from \MHz{3.5} to \MHz{33.5}, over a duration of \us{10} (\SI{3}{\mega\hertz\per\micro\second}), covering the measured resonant frequencies of the resonate and fire RTD neuron in the four cases of analysis investigated. Fig. \ref{fig:freqs:exp} shows the optical input (Fig. \ref{fig:freqs:exp}(a)) and the temporal response of each configuration of the photonic-electronic RTD circuit (Figs. \ref{fig:freqs:exp}(b-e)). As the frequency of the input optical signal approaches the resonant frequency of each of the four RTD circuits, the amplitude response increases until it is high enough to cause the RTD neuron to spike. In each of the four cases investigated, the resonant frequency of each RTD circuit derived from the measured optical impulse responses (measured in Fig. \ref{fig:imp:exp}) is marked by a vertical blue line in Figs. \ref{fig:freqs:exp}(b-e), matching the temporal locations of spike firing events from the RTD circuits in response to the chirped optical input signal.

\subsection{Spike-Based Frequency Filtering}

\begin{figure}[htbp]
    \centering
    \includegraphics[width=0.8\linewidth]{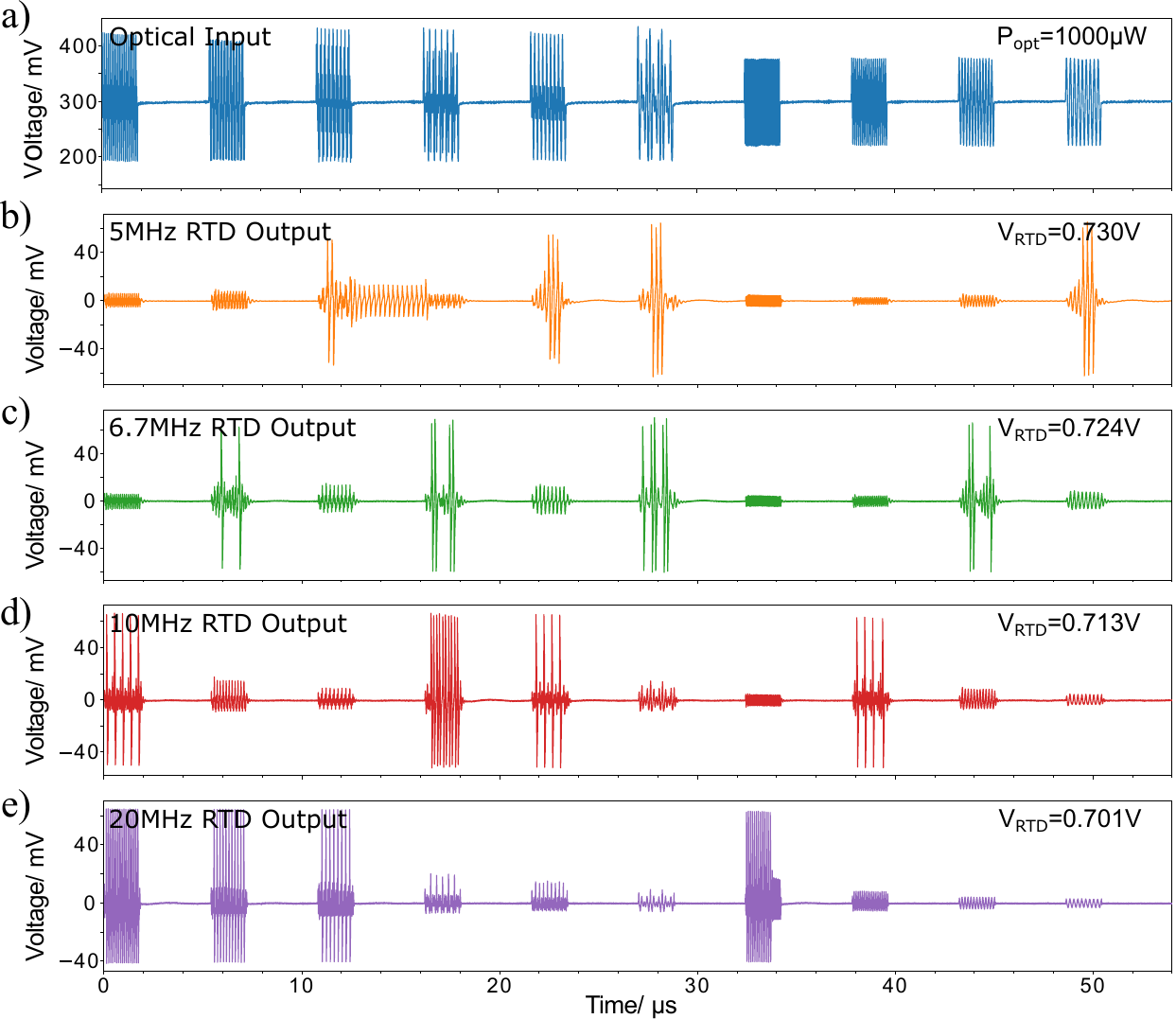}
    \caption{Frequency-selective spiking of the RTD array in response to a shared multi-tone input. (a) Optical input consisting of \us{2} bursts of sinusoidal modulation at the resonant frequencies of the four RTD configurations ($5$, $6.7$, $10$, and $20$ \MHz{}); the first six bursts (0-\us{30}) contain two frequencies simultaneously, the remaining four ($>$\us{30}) a single frequency each. (b–e) Voltage response of each RTD (bias voltage indicated). Each device spikes only when its target frequency is present, filtering out off-resonant components during the dual-frequency bursts and firing cleanly during the single-frequency bursts.}
    \label{fig:filter:exp}
\end{figure}

Fig. \ref{fig:filter:exp} experimentally demonstrates the capability of the optical resonate-and-fire RTD neurons to respond with spikes selectively with spike firing events to optical input signals matching their specific resonant frequency band, while remaining quiet in response to off-resonant frequencies. 

Fig. \ref{fig:filter:exp}(a) shows the input optical signal used in to demonstrate experimentally this time-frequency signal processing feature with resonate and fire RTD neurons. Fig. \ref{fig:filter:exp}(a) shows that the optical input signal used to demonstrate this feature was composed of \us{2} long bursts of sine waves, with frequencies at the measured resonant frequencies of the light-sensitive RTD neuron in each of the 4 configurations (i.e. $5, 6.7, 10, 20$ \MHz{} resonant frequency). The optical input with different frequency signals of Fig. \ref{fig:filter:exp}(a) was optically launched into the different RTD circuits individually, and the temporal outputs in each of the four configured cases are shown in Figs. \ref{fig:filter:exp}(b-e). The optical input signal is configured with bursts of the four individual frequencies (to verify that each resonate and fire RTD neuron responds correctly to its own specific resonant frequency), and with bursts formed by simultaneous frequency pairs to demonstrate the spiking frequency filtering operation provided by the photonic-electronic RTD resonate and fire neuronal model.

Fig. \ref{fig:filter:exp} reveals that during the time periods with monotonic optical input modulation (\us{30} onwards in Fig. \ref{fig:filter:exp}), the only RTD neurons that emit spike firing events are those for which the resonant frequency matches the optical input modulation frequency, confirming the tuneable resonate-and-fire response of the system. Moreover, during periods in which the optical input modulation consists of multiple frequency components (the blocks occurring before \us{30} in Fig. \ref{fig:filter:exp}), we observe that the light-sensitive RTD neurons can filter out off-resonant optical input signals, and continue to spike only when their target frequency is present in the input optical modulation in each case.

Figs. \ref{fig:filter:exp}(b-e) reveal that during the time periods with monotonic optical input modulation (\us{30} onwards in Fig. \ref{fig:filter:exp}(a)), the only photonic-electronic RTD neuron that emits spike firing events is precisely that whose resonant frequency matches the optical input modulation frequency, confirming the tuneable resonate-and-fire response of the system. Moreover, during temporal periods in which the optical input modulation signal consists of multiple frequency components (the bursts blocks formed by frequency pairs occurring before time-instant \us{30} in Fig. \ref{fig:filter:exp}(a)), Figs. \ref{fig:filter:exp}(b-e) reveal that the light-sensitive resonate and fire RTD neurons continue to spike only when their target frequency is present (even if in combination with other frequency components) in the input optical modulation launched in each case of analyses. This demonstrates experimentally the capability of resonate and fire RTD neurons to directly filter out off-resonant optical input signals, paving the way for novel ways of neuromorphic photonic encoding and processing functionalities.

\subsection{Photonic-Electronic RTD Cochlea}

Having demonstrated the tuneable frequency response of the resonate and fire dynamics of RTD neurons, and inspired by the efficient frequency encoding of incoming sound stimuli in animal auditory systems we now use a numerical model of the RTD neuronal circuit to propose and investigate a neuromorphic photonic-electronic ‘cochlea’ system. This consists of an array of light-sensitive RTD neurons, each configured with a different resonant frequency; hence drawing direct inspiration from biology. This photonic-electronic cochlea will be able to encode fast and efficiently Radio Frequency (RF) signals within a input optical carrier, into neuromorphic spatially-multiplexed electronic spike trains - analogously to how the basilar membrane in the human auditory system separates the frequency components of sound in the ear, causing hair cells in different regions to spike on a frequency-dependant basis.

\subsubsection{Numerical Model}

The RTD neuron circuit shown in Fig. \ref{fig:opening} (top right panel) can be modelled using Kirchoff's circuit laws, and treating the RTD as a nonlinear voltage-dependant conductor, with conductance described by a function $f(V)$\cite{Schulman1996Pbrc} (shown in Eq. \ref{eq:rtd:f_IV}). Eqs. \ref{eq:rtd:V} and \ref{eq:rtd:I} then describe the dynamics of the voltage and current in the RTD, given input bias voltage $V_0(t)$ and optical power $S_0(t)$ (in $\mu W$). The capacitance, inductance and resistance of the effective components in the circuit are represented by the parameters $C,L$ and $R$. $\kappa$ represents the strength of coupling between the input optical power and photocurrent generated in the RTD.

\begin{equation}
\label{eq:rtd:f_IV}
    \begin{aligned}
        f(V) = &A\ln\left[\frac{1+e^{(q/k_BT)(b-c+n_1V)}}{1+e^{(q/k_BT)(b-c-n_1V)}}\right]
        \times\left[\frac{\pi}{2}+tan^{-1}\left(\frac{c-n_1V}{d}\right)\right]\\&+H\left[e^{(q/k_BT)n_2V}-1\right]
    \end{aligned}
\end{equation}

\begin{align}
    \label{eq:rtd:V}
    C\dot{V} &= I-f(V)-\kappa S_0(t)\\
    \label{eq:rtd:I}
    L\dot{I} &= V_0(t)-V-RI,
\end{align}

The parameters in Eq. \ref{eq:rtd:f_IV} $A$, $b$, $c$ ,$d$, $n_1$, $n_2$, and $H$ are used to fit and match the features of modelled RTD to that of the experimentally measured RTDs, as described in \cite{PhysRevApplied.17.024072}. Table \ref{tbl:params} shows the parameters for the circuit values and $f(V)$ used in this work. These parameters were chosen as in \cite{PhysRevApplied.17.024072} to fit an experimentally determined IV curve.

\begin{table}[htbp]
    \centering
    \caption{Parameters used in the RTD model}
    \begin{tabular}[htbp]{@{}lll@{}}
    \hline
    Parameter Name & Value\\
    \hline
    $R$  & \SI{10}{\ohm} \\
    $L$  & \SI{126}{\nano\henry} \\
    $C$ &  \SI{0.002}{\pico\farad} \\
    $\kappa$ & \qty{0.1}{\ampere\per\watt} \\
    $A$ & \qty{-5.5e-5}{\ampere}\\
    $b$ & \V{0.033} \\
    $c$ & \V{0.113}\\
    $d$ & \qty{-2.8e-6}{\volt} \\
    $n_1$ & $0.185$ \\
    $n_2$ & $0.045$ \\
    $H$ & \qty{18e-5}{\ampere}\\ 
    \hline
    \end{tabular}
    \label{tbl:params}
\end{table}

\begin{figure}[htbp]
    \centering
    \includegraphics[width=0.8\linewidth]{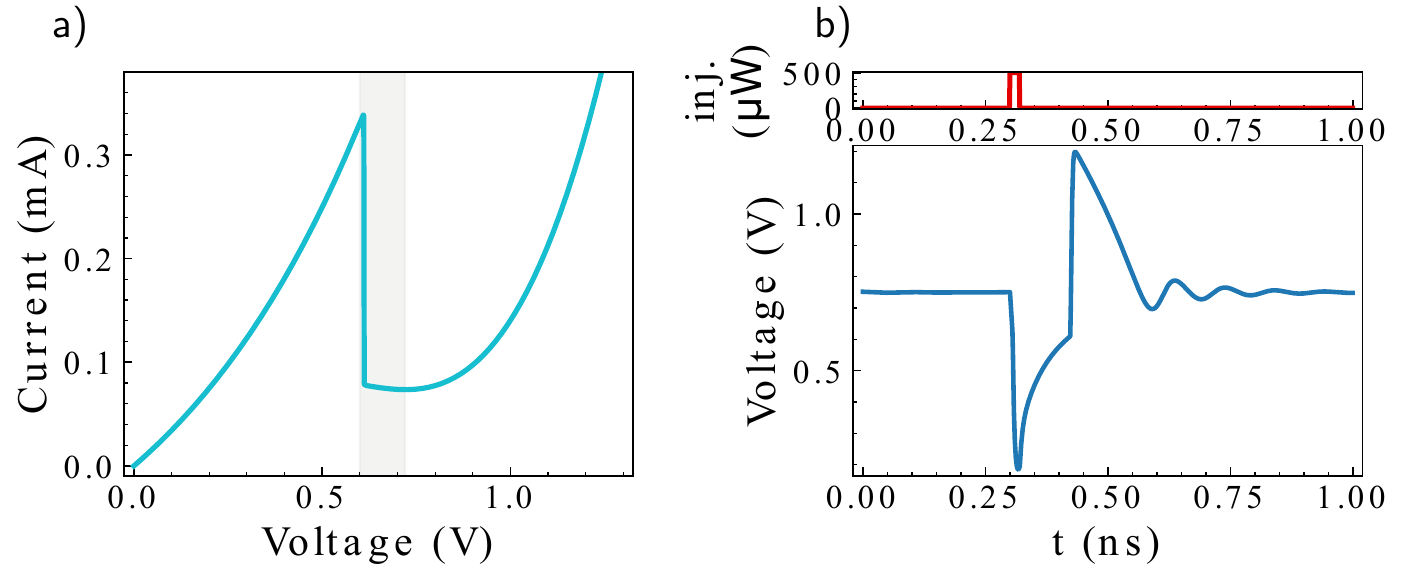}
    \caption{a) IV curve of the simulated RTD. The grey shading from \V{0.6} to \V{0.72} is the NDR region. b) A \ps{25} optical pulse of \uW{500} can trigger a fast ($<$\ps{300}) voltage spike in an RTD, when biased in the IV valley (\V{0.75})}
    \label{fig:sim-iv}
\end{figure}

Figure \ref{fig:sim-iv}(a) shows the IV curve of the simulated RTD, as defined by the function $f(V)$ in Eq. \ref{eq:rtd:f_IV}. The NDR region, from \V{0.6} to \V{0.72} is shaded in grey. When biased near the edge of the NDR region, the RTD is able to produce excitable voltage spikes (under both electronic or optical excitation) via transitions in and out of the NDR region \cite{PhysRevApplied.15.034017}. Fig. \ref{fig:sim-iv}(b) plots an example of an excitable spike fired by the simulated RTD when subject to the injection of an optical pulse (top plot, in red) set with \ps{25}-long duration and \uW{500} optical power.

The parameters selected during the modelling of the RTD neuron were purposely chosen to highlight the potential for the high-frequency ($>\,GHz$), energy-efficient operation ($\sim\,$\SI{1}{\pico\joule}) of RTD technology (due to the ultrafast electron tunnelling effects at the core of their operation) \cite{PhysRevApplied.17.024072} underpinning the photonic-electronic cochlea system of this work. Therefore, whilst the voltage boundaries of the NDR region achieve similar values to those for the experimental RTD, the numerical results realise much higher operation speeds than those achieved in the measurements, due to parasitic setup limitations in the experimental setup. The results from simulated reproductions of the previously demonstrated experiments are shown in Supplementary Figures (S1)-(S3), verifying that the numerical model can accurately reflect observed experimental behaviour up to \GHz{} speeds.

Our model of the cochlea consists of the numerical simulation of 25 RTD neurons, with the values of inductance $L$ and capacitance $C$ chosen to be in a constant ratio $L=2\pi\cdot10^7\cdot C$, and adjusted to set the resonant frequency $\omega_0=1/\sqrt{LC}$ to differently tuned values. Fixing the ratio $L/C$ across all RTD channels forming the cochlea holds the characteristic impedance (and hence the damping and spike shape) approximately constant across the array, so that individual RTD neurons differ only in resonant frequency rather than in their qualitative dynamical behaviour.
The resonant frequencies of each neuron were set in the range of 1-\GHz{25}, such that the n\textsuperscript{th} RTD had a resonant frequency of $n$\,GHz. Such frequency bands can be found in next-gen communications systems \cite{MartinM.2008Gmot}.

\begin{figure}[htbp]
    \centering
    \includegraphics[width=0.8\linewidth]{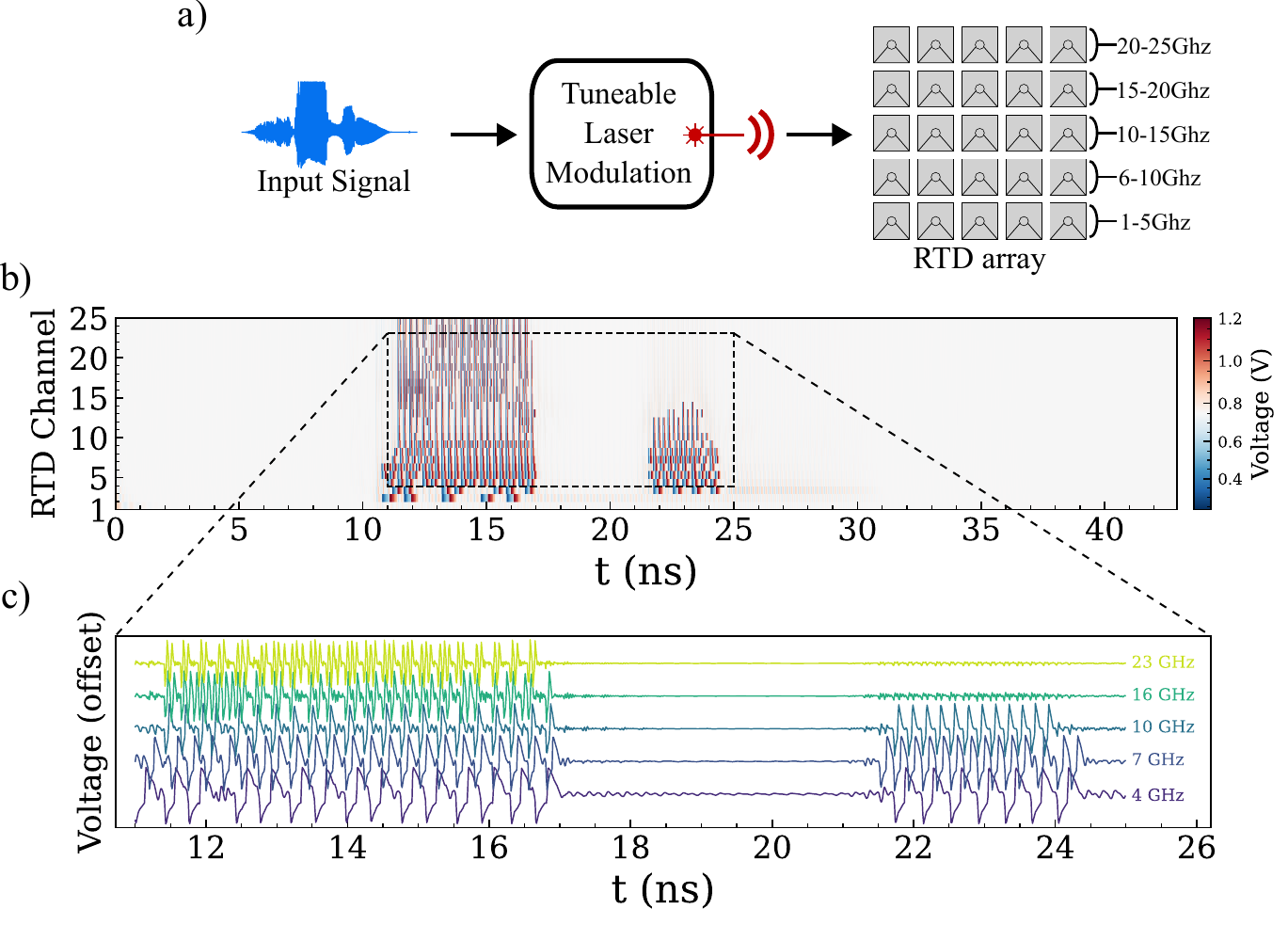}
    \caption{Operation of the photonic-electronic RTD cochlea. a) The input signal (a sample of the spoken digit 'seven') is used to modulate the intensity of the output of a tuneable laser. The light is then divided equally and injected into each of the 25 RTDs making up the cochlea. Each RTD in the array is tuned to a different resonant frequency, spaced by \GHz{1} from \GHz{1} to \GHz{25}. b) Voltage response of all 25 RTD channels over time, plotted as a heatmap. The dashed box indicates the region expanded in (c). c) Zoomed voltage traces for five selected RTDs (with resonant frequency $4$, $7$, $10$, $16$, and \GHz{23}; vertically offset for clarity)}
    \label{fig:cochlea_setup}
\end{figure}

This simulated setup formed by the light-driven array of 25 RTD resonate and fire neurons with tuneable frequency operation is depicted in Fig. \ref{fig:cochlea_setup}(a). The linear spacing (from 1 to \GHz{25}) of the RTD neuron frequencies was chosen for the simplicity of this demonstration - a logarithmic distribution of frequency channels may be more suitable for future implementations of our artificial cochlea system for application to processing of time-frequency RF/audio signals. Fig. \ref{fig:cochlea_setup}(a) shows that each of the 25 modelled RTD neurons in the array is driven with the same optical input (time-frequency) signal, with each responding with spike firing events only at times when their specific resonant frequencies occur, as shown in Fig. \ref{fig:cochlea_setup}(b) (and in the inset in fig. \ref{fig:cochlea_setup}(c)). 

\begin{figure}[htbp]
    \centering
    \includegraphics[width=0.8\linewidth]{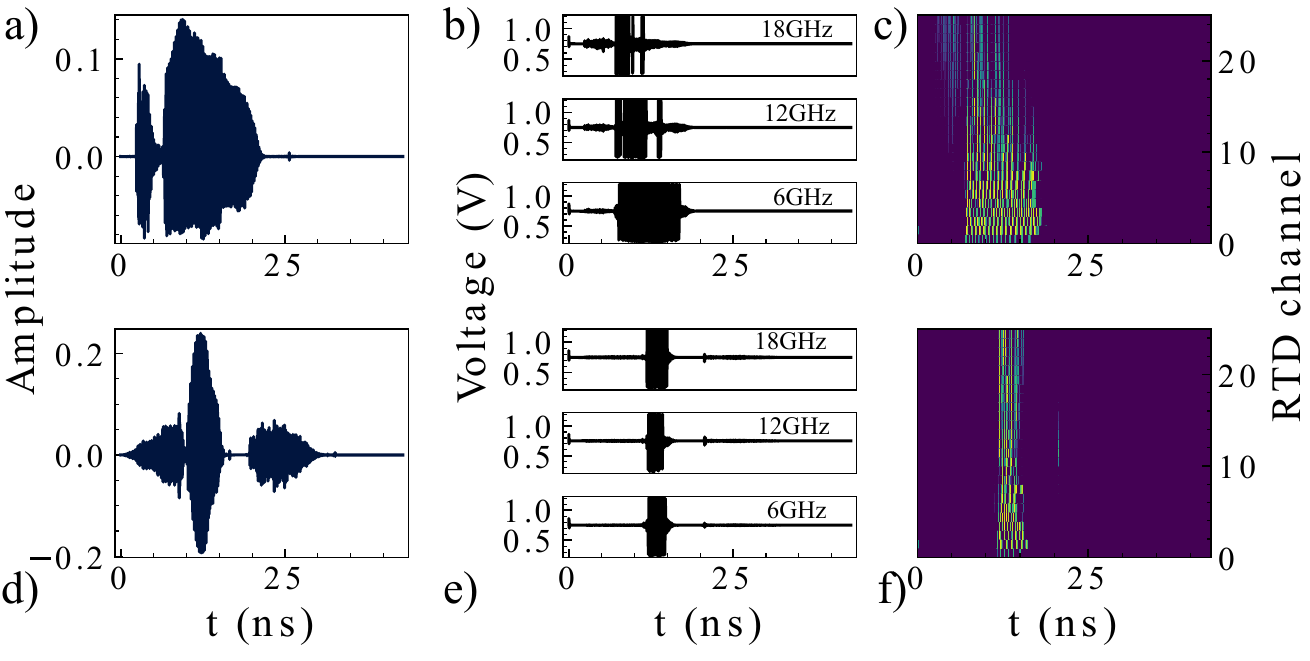}
    \caption{Example encoding of a single spoken sample of the digit "two" (a,b,c) and "six" (d,e,f) by the simulated 25-channel RTD cochlea. (a,d) Input audio waveform. (b,e) Voltage response of three example RTD channels, each tuned to a different resonant frequency (\GHz{6}, \GHz{12} and \GHz{18}), spiking when their target frequency is present in the sample. (c,f) Spike trains for the 25 RTD array, showing the spatially multiplexed spike-train representation of the signal's evolving frequency content.}
    \label{fig:encoding:sim}
\end{figure}

\begin{figure}[htbp]
    \centering
    \includegraphics[width=0.8\linewidth]{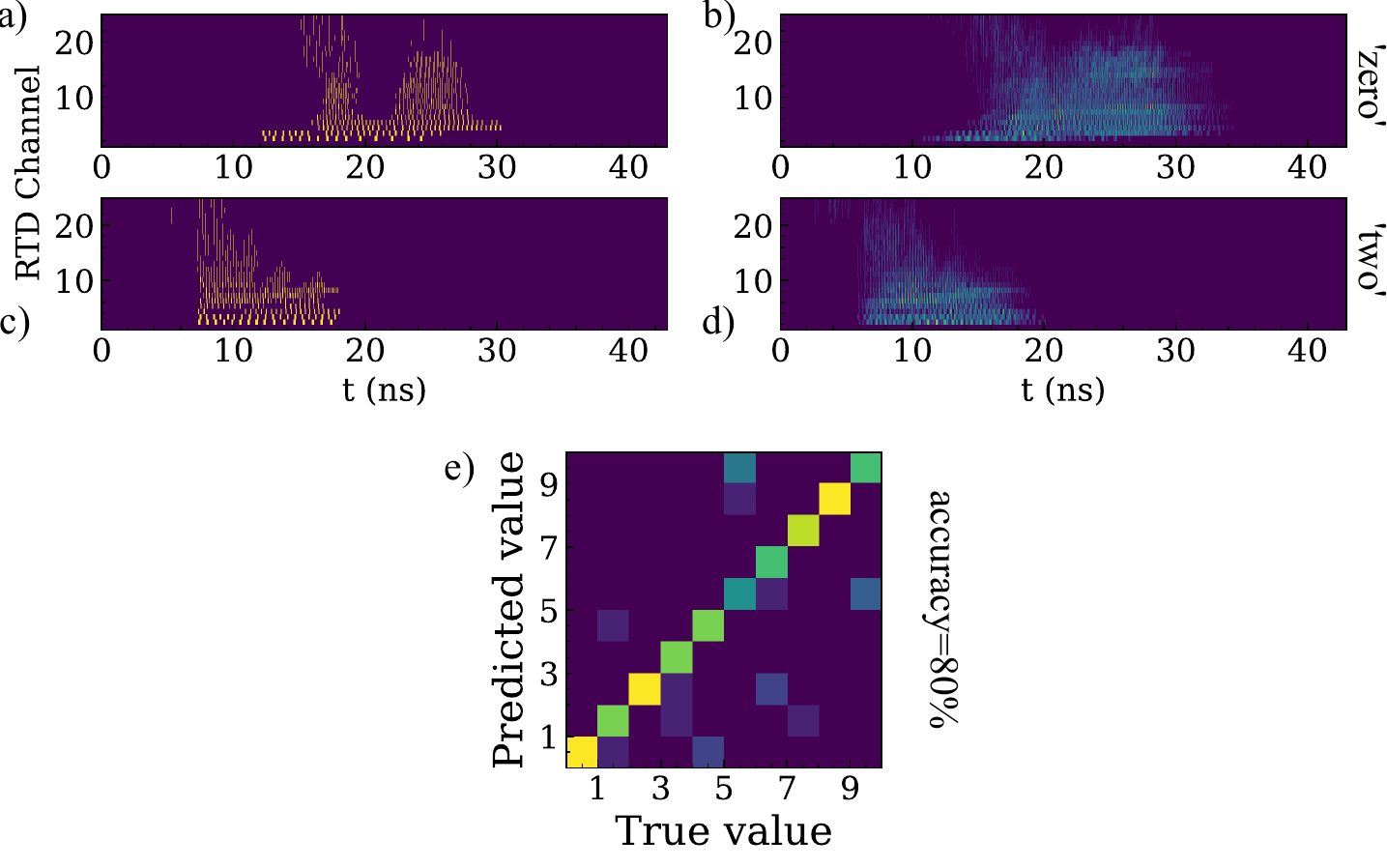}
    \caption{ Encoding of the Heidelberg spoken-digit dataset into GHz-rate spike trains using the simulated 25-channel RTD cochlea. a-d) example spike-train encodings of digits "zero" (a) and "two" (c), with corresponding composite "key" (b,d) (formed by overlaying spike trains from multiple samples of the same digit). e) confusion matrix of predicted vs. true digit, obtained by cosine-similarity comparison of each test spike train against the composite keys. For this confusion matrix the accuracy was 80\%.}
    \label{fig:cochlea_encoding}
\end{figure}

Figs. \ref{fig:encoding:sim} and \ref{fig:cochlea_encoding} demonstrate the application of the proposed neuromorphic photonic-electronic RTD cochlea system to the encoding and processing of incoming RF signals at speed (GHz rates) and efficiently (at sub-pJ/spike rates). For the demonstration in Figs. \ref{fig:encoding:sim} and \ref{fig:cochlea_encoding} audio signal samples from the Heidelberg spoken digit dataset \cite{CramerBenjamin2022THSD} were chosen as input signals. These were properly resampled from their original (slow Hz-Khz) speeds to the GHz-rates inputs supported by the photonic-electronic RTD cochlea array, prior to their optical injection into the cochlea system. In response to this (time-frequency) input optical modulations the individual RTD neurons in the cochlea array will fire spikes only when their respective resonant frequencies are present in the sample. Two examples of this encoding process implemented by the proposed RTD cochlea for two different spoken-digit samples are shown in Figure \ref{fig:encoding:sim}. Specifically, Figs. \ref{fig:encoding:sim}(a-c) and \ref{fig:encoding:sim}(d-f) show respectively the response of the system under the application of a digit ‘two’ and a digit ‘six’ from the Heidelberg spoken digit dataset, respectively. Here, the optical inputs (i.e. resampled audio waveforms in Figs. \ref{fig:encoding:sim}(a) and \ref{fig:encoding:sim}(e), respectively) drive all 25 RTD channels simultaneously, three of which are shown individually in each case in Figs. \ref{fig:encoding:sim}(b) and \ref{fig:encoding:sim}(e). The latter show that the three independent RTD channels spike during the temporal windows in which their target frequency dominates the local spectral content of the optical input signal. Finally, the 2D maps in Figs. \ref{fig:encoding:sim}(c) and \ref{fig:encoding:sim}(f) show in turn the spatially-multiplexed, cochlea-like spiking output representations of the encoded spoken digits ‘two’ and ‘six’ in each case, delivered by the photonic-electronic RTD cochlea array. These spike-encoded signals could be subsequently sent to post-processing stages for further classification or decoding purposes.

In our numerical studies shown in Figs. \ref{fig:encoding:sim} and \ref{fig:cochlea_encoding}, the audio signal is converted into the high-speed RF optical modulation (at the timescales supported by the system) at a rate of of \ps{1} per sample. This conversion provides the most powerful frequency components for the input signal to lie in the 5-\GHz{20} range. The amplitude of the entire signal is then normalised into the range $[0, 1)$, before being multiplied by 500 to reflect the \uW{500} optical power being sent to the photonic-electronic RTD array. Supplementary Fig. (S4) shows examples of the obtained RTD voltage traces for one sample of each digit in the dataset, demonstrating the per-digit differences in spike patterns.

Detection of spikes in the voltage output of each RTD in the array is done by thresholding the voltage trace, finding times when the voltage is $>$\V{1}, resulting in a $25 \times 43000$ array with values 0 or 1. After the encoding stage implemented by the photonic-electronic RTD cochlea, the new RF spike-encoded signals can be sent for post-processing and classification. To showcase this, in this work we applied a total of 200 audio samples (20 for each of the spoken digit from ‘zero’ to ‘nine’) of the Heidelberg spoken digit dataset (properly resampled at GHz rates prior to injection) to the neuromorphic photonic-electronic RTD cochlea, which encoded these into spatially-multiplexed spiking outputs. After this neuromorphic frequency spike encoding stage was performed with the cochlea system of this work, we implemented a basic algorithmic stage to retrieve the encoded spoken digit inputs from their resulting set of spatially-multiplexed voltage spike trains. The devised algorithm implemented in this work draws inspiration from the hyperdimensional computing paradigm  \cite{KleykoDenis2022VSAa} and operates by simply comparing newly produced spike-encoded signals to a set of known spike trains for each spoken digit class. In essence, for each spoken digit case (0-9), a ‘key’ is made, by taking the mean of the spike arrays of 10 samples of that digit. These keys can then be compared to every new spike-encoded output (‘test’ signal) delivered by the photonic-electronic cochlea following the arrival of an unknown spoken digit inputs. This comparison between test and key signals is carried out using the cosine similarity (after flattening each spike array of key and test sample into single-dimensional vectors). The key with which the test data has the highest cosine similarity is taken as the decoded value (Retrieved spoken digit in this case). The cosine similarity is a metric used in hyperdimensional computing \cite{KleykoDenis2022VSAa} to compare large, sparse binary vectors such as those produced in this spike encoding process, and is given by Eq. \ref{eq:css} for vectors $x$ and $y$:

\begin{equation}
    css(\mathbf{x},\mathbf{y}) = \frac{x\cdot y}{|x||y|}
    \label{eq:css}
\end{equation}

In this work, 10 samples of each digit were used to compose their respective keys, and 10 further individual samples of each spoken digit inputs were tested against those keys. Fig. \ref{fig:cochlea_encoding} illustrates this processes, with two individual exemplar cases for a spoken digit ‘zero’ and a spoken digit ‘two’ shown in Fig. \ref{fig:cochlea_encoding}(a). The left column plots in Fig. \ref{fig:cochlea_encoding}(a) show the spike trains generated by the cochlea following the arrival of these two distinct samples (spike test signals). The right column plots in Fig. \ref{fig:cochlea_encoding}(b) show the constructed ‘keys’ for the spoken digits ‘zero’ and ‘two’ following the processes outlined above. The clear similarities between the ‘test’ signals and ‘keys’ in Fig. \ref{fig:cochlea_encoding} illustrate graphically the spike encoding capability of the cochlea system and the algorithmic decoding strategy implemented. This is further highlighted in the confusion matrix in Fig. \ref{fig:cochlea_encoding}(e), which shows the success rate of the decoding process implemented (using the aforementioned key comparison algorithm) to retrieve the spoken digit information encoded in the spatially-multiplexed spike-trains generated by the photonic-electronic RTD cochlea. Fig. \ref{fig:cochlea_encoding} shows that 80\% of the spoken digits tested were correctly decoded, showing that the neuromorphic spike train ‘cochlea’ encoding mechanism proposed and investigated in this work reliably preserves information about the input data. This performance exceeds that obtained using a feedforward spiking neural network and is on par with recurrent spiking neural networks \cite{CramerBenjamin2022THSD},but less than more complex SNNs \cite{SunPengfei2025Tpas}) This decoding method is not intended to represent an optimised classifier, as only a direct and basic comparison algorithm was performed during post-processing, without any additional training algorithms or further machine learning processes, but rather to demonstrate that the spike-encoded representation delivered by the photonic-electronic cochlea system can retain sufficient class-distinguishing structure to support classification of previously unseen samples using a simple, non-parametric comparison, thus, highlighting the potentials of the proposed cochlea architecture to encode complex time-frequency optical/RF signals at very high-speeds (reaching GHz rates) and efficiently (at sub-pJ/spike), for future integration with (light-powered) neuromorphic signal processing architectures using spiking representations and spiking neural networks for further processing.

\section{Conclusion}

This work demonstrates experimentally the operation of light-sensitive Resonant Tunnelling Diodes (RTDs) as resonate-and-fire neurons, which emit spikes in response to optically modulated input signals within a specific frequency band. Additionally, we show that the frequency of the resonant response of the RTD neurons can be controllably tuned by varying the reactance of the circuit elements surrounding the RTD itself. We show experimentally that the resonant frequency of an RTD resonate-and-fire spiking neuron can be tuned over an order of magnitude (between 5-\GHz{20} in our experiments, but a larger tuning range may be possible) simply by varying the parasitic reactance of its driving circuit (implemented in this work through the addition of extra lengths of cabling to the circuit). We further demonstrated experimentally that photonic-electronic RTD neurons operating at different resonant frequencies, while driven by a common optical input signal, selectively respond to distinct frequency bands within the optical input. In doing so, the RTD neurons suppress off-resonant components, even when multiple frequency components are simultaneously present, and generate spikes only in response to frequency components that lie within their respective resonance bands; thus, opening new routes for their use in light-driven frequency spike-encoding of data inputs (RF, audio, etc.) required by neuromorphic (photonic-electronic) processing and sensing hardware.

Finally, we proposed and investigated numerically a photonic-electronic ‘cochlea’, comprising an array of photonic-electronic RTD resonate and fire neurons designed to emulate the spatially multiplexed spiking activity of auditory nerves in the inner ear, but at ultrafast speed (up to GHz rates) and efficiently. In the proposed configuration, 25 light-sensitive RTDs, with tuned resonant frequencies spanning 1-\GHz{25}, were simulated under a common optical data modulated input. The RTD neurons generated spikes in response to variations in the power-frequency distribution of the optical input modulation signal, thereby encoding it as an array of electronic spike trains. The information-storage capacity of this spike-based representation was evaluated using a simple decoding scheme based on the cosine similarity between the flattened spike-train representations of labelled and unlabelled inputs. The operation of the photonic-electronic ‘cochlea’ system was investigated under the input of audio signals from the Heidelberg spoken digit dataset, properly resampled at the GHz rates enabled by optimised RTD neurons.

Overall, our numerical and experimental results in this work, demonstrate the potential of photonic-electronic spiking RTD neurons as robust, high-speed resonate-and-fire elements for fast signal processing of radio-frequency signals. These findings establish RTDs as promising candidates for ultrafast, energy-efficient, spiking neuromorphic photonic-electronic systems able to operate with complex time-frequency signals using neuro-inspired spike representations. Moreover, their compatibility with photonic technologies operating at key infrared telecommunication wavelengths of \SI{1.3}{\micro\meter} and \SI{1.55}{\micro\meter}, together with high-speed electronic platforms, positions RTDs as potentially enabling components for a broad range of future neuromorphic photonic-electronic hardware architectures for computing and sensing functionalities.

\begin{backmatter}

\bmsection{Funding}

The authors acknowledge support from the UK Multidisciplinary Centre for Neuromorphic Computing (UKRI982), the EU Pathfinder Open project ‘SpikePro’ (Grant ID 101129904),from the Fundação para a Ciência e a Tecnologia (FCT, projects 2022.03392.PTDC – META-LED, and ERC-PT-A), and from the Fraunhofer Centre for Applied Photonics, FCAP.

\bmsection{Disclosures}

The authors declare no conflict of interest.

\bmsection{Data Availability}

Data underlying the results presented in this paper are available in the University of Strathclyde Pure repository: https://doi.org/10.15129/6c137809-fbee-41ef-ba07-25bd1bcc7100

\end{backmatter}

\bibliography{bibliography}






\end{document}